\documentclass[aps,superscriptaddress,prc,twocolumn,nofootinbib]{revtex4}

\usepackage{graphicx}
\usepackage{epstopdf}
\usepackage{subfigure}
\usepackage{epsfig}
\usepackage{amsmath,amssymb,amsfonts}
\usepackage{color}
\usepackage[utf8]{inputenc}
\allowdisplaybreaks
\usepackage[bookmarks,
                bookmarksopen = true,
                bookmarksnumbered = true,
                linktocpage,
                colorlinks = true,
                linkcolor = blue,
                urlcolor  = blue,
                citecolor = blue,
                anchorcolor = green,
                hyperindex = true,
                hyperfigures]
                {hyperref}
\usepackage{multirow}
\usepackage{array}

\begin{document}

\title{Energy-energy correlator as a probe of the vacuum-to-medium transition and parton mass scales in jet quenching}

\author{Wen-Jing Xing}
\affiliation{School of Nuclear Science and Technology, University of South China, Hengyang, Hunan, 421001, China}

\author{Shanshan Cao}
\email{shanshan.cao@seu.edu.cn}
\affiliation{School of Physics, Southeast University, Nanjing, Jiangsu, 211189, China}

\author{Guang-You Qin}
\email{guangyou.qin@mail.ccnu.edu.cn}
\affiliation{Institute of Particle Physics and Key Laboratory of Quark and Lepton Physics (MOE), Central China Normal University, Wuhan, Hubei, 430079, China}

\date{\today}


\begin{abstract}

Significant nuclear modification of jet energy-energy correlator (EEC) has been observed in heavy-ion collisions relative to proton-proton collisions at the LHC, offering great potential to unveil interactions between jets and quark-gluon plasma (QGP) across different scales. However, challenges remain in a quantitative description of the jet EEC data in heavy-ion collisions. We refine the linear Boltzmann transport (LBT) model for jet-QGP interactions by matching vacuum parton shower to in-medium parton transport at a medium scale of $Q_{\mathrm{M}} = 2$~GeV. Within this framework, we present numerical results for the nuclear modification of the jet EEC for various jet cone sizes and transverse momentum intervals, which provide a good description of the experimental data from both the CMS and ALICE collaborations. Our study indicates that the small-angle enhancement is mainly driven by the jet selection bias, the intermediate-angle suppression by parton energy loss, and the large-angle enhancement by medium-induced radiation and medium response. We further predict the nuclear modification of the $D$-tagged and $B$-tagged jet EECs, finding that both their intermediate-angle suppression and large-angle enhancement are weaker than those of light-flavor jets, owing to mass effects in jet-QGP interactions. These results confirm the jet EEC as a differential probe of jet modification in the QGP.

\end{abstract}

\maketitle


\section{Introduction}
\label{sec:Introduction}

Ultra-relativistic nucleus-nucleus collisions at the Relativistic Heavy-Ion Collider (RHIC) and the Large Hadron Collider (LHC) create a deconfined state of strongly interacting matter, the quark-gluon plasma (QGP)~\cite{Gyulassy:2004zy,Jacobs:2004qv,Busza:2018rrf,Elfner:2022iae}. Among the most important signatures of QGP formation are anisotropic flow and jet quenching. The anisotropic flow, which measures the anisotropy of the momentum distribution of the final-state particles, has been successfully explained by relativistic hydrodynamic models~\cite{Romatschke:2017ejr,Rischke:1995ir,Heinz:2013th,Gale:2013da,Huovinen:2013wma,Zhao:2017yhj,Zhao:2018lyf,Zhao:2022ayk}. Jets are collimated sprays of particles developed from sequential splittings of highly energetic quarks and gluons born in the initial hard partonic scatterings. As they traverse the QGP medium, jet partons undergo elastic and inelastic interactions with the medium constituents, serving as tomographic probes of the microscopic properties of the QGP~\cite{Cao:2020wlm,Wang:2025lct,Mehtar-Tani:2025rty,Cao:2022odi,Cao:2024pxc}. The jet transport coefficient inside the QGP extracted from the jet suppression data is an order of magnitude larger than that inside a cold nucleus~\cite{JET:2013cls,JETSCAPE:2021ehl,Xie:2022ght,Chen:2024epd}. Combined analyses of jet observables can further constrain intrinsic properties of the QGP, such as its viscosity and equation of state~\cite{Karmakar:2023ity,Liu:2023rfi}. Beyond jet suppression, significant attention has been paid to jet substructures~\cite{Chien:2015hda,Casalderrey-Solana:2016jvj,Tachibana:2017syd,KunnawalkamElayavalli:2017hxo,Luo:2018pto,Chang:2017gkt,Mehtar-Tani:2016aco,Milhano:2017nzm,Chen:2020tbl,Jing:2025bwi}, jet-correlated hadron distributions~\cite{Qin:2009bk,Chen:2017zte,Zhang:2018urd,Chen:2020tbl,Yang:2021qtl}, and hadron chemistry inside and around the jets~\cite{Chen:2021rrp,Luo:2021voy,Luo:2024xog,Yi:2026fpw}.

Energy correlators originated in early studies of QCD energy flow and event shapes~\cite{Basham:1977iq,Basham:1978bw,Basham:1978zq}, and were recast as fundamental energy-flow observables in conformal field theories~\cite{Hofman:2008ar}. Building on this perspective, correlator-based reformulations have made the $N$-point energy correlator directly applicable to the phenomenology of jet substructure~\cite{Chen:2020vvp,Komiske:2022enw}. These developments have further stimulated extensive theoretical studies on these promising observables~\cite{Andres:2022ovj,Craft:2022kdo,Chen:2022muj,Liu:2023aqb,Andres:2023xwr,Devereaux:2023vjz,Andres:2023ymw,Lee:2023npz,Yang:2023dwc,Barata:2023bhh,Chen:2024bpj,Andres:2024ksi,Bossi:2024qho,Andres:2024hdd,Xing:2024yrb,Barata:2024bmx,Liu:2024lxy,Alipour-fard:2024szj,Fu:2024pic,Barata:2024wsu,Andres:2024xvk,Barata:2024ukm,Apolinario:2025vtx,Barata:2025fzd,Mantysaari:2025mht,Zhao:2025ogc,Guo:2025qnz,Fu:2025hpc,Barata:2026pgh,Chen:2024quk,Guo:2025zwb,Song:2025bdj,Liu:2025ufp,Ke:2025ibt,Lin:2026knv,Duan:2026icj,Yang:2026bsk}. Measurements of the jet energy-energy correlator (EEC) in proton-proton collisions at RHIC~\cite{STAR:2025jut} and the LHC~\cite{CMS:2024mlf,ALICE:2024dfl} successfully revealed the characteristic angular transition from perturbative parton shower to non-perturbative hadronization. Recently, the CMS collaboration released the first measurement of EEC within single inclusive jets in $\mathrm{Pb}+\mathrm{Pb}$ collisions at $\sqrt{s_{\mathrm{NN}}}=5.02$~TeV~\cite{CMS:2025ydi}, which exhibits significant enhancement relative to that in $p+p$ collisions at both small and large angular separations. Preliminary ALICE results in $\mathrm{Pb}+\mathrm{Pb}$ collisions with a smaller jet radius do not yet show a clear large-angle enhancement~\cite{Rai:2025qmEEC}.

Before the experimental measurement of the jet EEC in heavy-ion collisions, this observable had already been extensively explored in theoretical studies. The first applications of the jet EEC to nuclear media~\cite{Andres:2022ovj,Andres:2023xwr} showed that their angular structure can identify the dynamics of color coherence in medium-modified parton splittings. This clean picture becomes complex in realistic heavy-ion environments, where medium response, energy loss and transverse-momentum broadening can also leave distinct angular imprints on the EEC~\cite{Yang:2023dwc,Barata:2023bhh,Andres:2024ksi,Xing:2024yrb}. Analytic work~\cite{Barata:2024ukm} further showed that hydrodynamic response from the jet-induced wake can generate a universal contribution to the EEC of inclusive heavy-ion jets at large angles. Selection bias induced by jet energy loss has also been recognized as a central challenge in interpreting jet substructure in heavy-ion collisions. To mitigate this effect, a correlator-based double ratio was recently proposed to suppress the leading energy-loss bias while retaining sensitivity to genuine medium-induced modifications~\cite{Andres:2024hdd}. In addition, Ref.~\cite{Apolinario:2025vtx} showed that medium-induced changes in the quark-to-gluon jet composition can affect the nuclear modification of the single inclusive jet EEC at small angles. 

Despite these developments, a quantitative description of the full angular structure of the jet EEC measured in heavy-ion experiments remains nontrivial. One source of uncertainty is the matching between the high-virtuality vacuum-like shower and the subsequent in-medium transport stage. During the evolution of a highly virtual parton from the hard scale \(Q\sim \hat{p}_{\mathrm{T}}^{\mathrm{hard}}\) (transverse momentum exchange in the initial hard partonic scattering) to its hadronization scale \(Q_\mathrm{h}\gtrsim \Lambda_{\mathrm{QCD}}\), the scale-dependent partonic content of a jet may already become exposed to the QGP. Recently, the updated LBT framework~\cite{Dang:2026ezw} introduced a switching scale ($Q_{\mathrm{M}} > Q_{\mathrm{h}}$) to reorganize the modular treatment of jet evolution, significantly improving the simultaneous description of hadron and jet suppression in heavy-ion collisions and thus enabling a quantitative investigation on the hadron-triggered jets~\cite{Jing:2025bwi}. By incorporating this updated version of LBT, the CoLBT-hydro framework also achieved a satisfactory description of the jet EEC measured by CMS~\cite{Yang:2026bsk}. These studies suggest that the transition scale between vacuum-like shower and in-medium transport plays an important role in the nuclear modification of jets and jet substructures in heavy-ion collisions. This scale was also introduced in the JETSCAPE framework~\cite{JETSCAPE:2017eso,JETSCAPE:2021ehl} and the LIDO model~\cite{Ke:2020clc}. However, why this scale affects the jet EEC has not yet been clearly explained. This work aims to reveal the impact of the transition scale on the jet EEC and improve the quantitative description of the jet EEC measured by the CMS and ALICE collaborations. We further predict the EEC of heavy-flavor tagged jets and examine the sensitivity of the EEC to the mass scale of partons inside jets.

\section{Jet parton production, evolution, and hadronization}
\label{sec:Model introduction}

We use the Pythia~8 event generator~\cite{Sjostrand:2006za,Sjostrand:2014zea} to simulate the initial hard parton production from nucleon-nucleon collisions and the subsequent vacuum shower of jet partons. In our previous study~\cite{Xing:2024yrb}, the vacuum shower stops when the virtuality of a given parton drops below the hadronization scale $Q_{\mathrm{h}}=0.5$~GeV in both proton-proton ($p+p$) and nucleus-nucleus ($\mathrm{A}+\mathrm{A}$) collisions. In $p+p$ collisions, the jet partons are then converted into hadrons, whereas in $\mathrm{A}+\mathrm{A}$ collisions they are fed to the LBT model for medium modification and then converted into hadrons. However, in the presence of a QGP medium, a hard parton's virtuality drop from its vacuum-like splitting can be balanced by its virtuality gain from being scattered by the medium. Therefore, jet-QGP interactions can occur at a medium scale ($Q_{\mathrm{M}}$) higher than $Q_{\mathrm{h}}$. After jet partons exit the QGP, their vacuum shower can resume, taking them down to $Q_{\mathrm{h}}$ for hadronization. It was suggested in Refs.~\cite{Dang:2026ezw,Jing:2025bwi} that with $Q_{\mathrm{M}} = 2$~GeV, the linear Boltzmann transport (LBT) model is able to provide a simultaneous description of the suppression factors of charged hadrons, full jets, and hadron-triggered jets. We keep using this value of $Q_{\mathrm{M}}$ in $\mathrm{A}+\mathrm{A}$ collisions and investigate its impact on the jet EEC.

Once the vacuum parton shower pauses at $Q_{\mathrm{M}}$, we calculate the formation time ($\tau_\mathrm{f}$) for each shower parton according to the cumulative splitting times along its ancestral branching history~\cite{Zhang:2022ctd}. During their formation time, jet partons are assumed to stream freely from the initial hard scattering vertices, whose coordinates are sampled using the Monte Carlo Glauber model~\cite{Miller:2007ri}. These jet partons are then fed to the LBT model~\cite{Cao:2016gvr,Xing:2019xae,Luo:2023nsi} for their scatterings with the QGP. The local temperature and flow velocity of the QGP medium are provided by the CLVisc hydrodynamics simulation~\cite{Pang:2018zzo,Wu:2021fjf}. Jet partons are also assumed to stream freely before the initial time ($\tau_0$ = 0.6~fm/$c$) of the hydrodynamic evolution of the QGP. 

Within the LBT model, the following Boltzmann equation is solved in the local rest frame of the medium for the evolution of the phase space distribution of jet partons $f_a(\vec{x}_a,\vec{p}_a,t)$:
\begin{equation}
\label{eq:Boltzmann}
	p_a \cdot \partial f_a = E_a\left[C^{\rm el}(f_a) + C^{\rm inel}(f_a)\right].
\end{equation}
Here, $p_a=(E_a,\vec{p}_a)$ denotes the four-momentum of the jet parton $a$, $C^{\rm el}$ and $C^{\rm inel}$ are the collision integrals for elastic and inelastic processes, respectively. The elastic scattering rate of a jet parton inside the medium can be extracted from $C^{\rm el}$ as
\begin{align}
\label{eq:rate}
\Gamma_a^\mathrm{el}&(E_a,T)=\sum_{b,(cd)}\frac{\gamma_b}{2E_a}\int \prod_{i=b,c,d}\frac{d^3p_i}{E_i(2\pi)^3} f_b(E_b,T) \nonumber\\
&\times [1\pm f_c(E_c,T)][1\pm f_d(E_d,T)] S_2(\hat{s},\hat{t},\hat{u})\nonumber\\
&\times (2\pi)^4\delta^{(4)}(p_a+p_b-p_c-p_d)|\mathcal{M}_{ab\rightarrow cd}|^2,
\end{align}
where $b$ represents a medium parton, $c$ and $d$ represent the final states of $a$ and $b$, respectively. The sum is over all possible flavors of $b$, $c$, and $d$, $\gamma_b$ is the spin-color degeneracy factor of $b$, $T$ is the medium temperature, $f_i$ ($i=b,c,d$) takes the Bose (Fermi) distribution for gluons (quarks) in the medium rest frame, and $|\mathcal{M}_{ab\rightarrow cd}|^2$ is the squared scattering amplitude for an $ab\rightarrow cd$ process. To avoid divergence in the matrix element at the leading order, the function $S_2(\hat{s},\hat{t},\hat{u})=\theta(\hat{s}\ge 2\mu_\mathrm{D}^2)\,\theta(-\hat{s}+\mu^2_\mathrm{D}\le \hat{t} \le -\mu_\mathrm{D}^2)$ is introduced, in which $\hat{s}$, $\hat{t}$, $\hat{u}$ are the Mandelstam variables and $\mu_{\rm{D}}^2=4\pi\alpha_\mathrm{s}T^2(N_c + N_f/2)/3$ is the Debye screening mass, with $N_c=3$ and $N_f=3$ the color and flavor numbers, respectively. We assume light-flavor quarks and gluons are massless, and use $m_c=1.3$~GeV for charm quarks and $m_b=4.2$~GeV for bottom quarks.

Scatterings that induce gluon bremsstrahlung are categorized as inelastic scatterings. Their rates are related to the number of emitted gluons per unit time as
\begin{equation}
\label{eq:gluonnumber}
\Gamma_a^\mathrm{inel} (E_a,T,t) = \int dzdk_\perp^2 \frac{1}{1+\delta^{ag}}\frac{dN_g^a}{dz dk_\perp^2 dt},
\end{equation}
in which the gluon emission spectrum ${dN_g^a}/(dz dk_\perp^2 dt)$ is taken from the higher-twist energy loss calculation~\cite{Wang:2001ifa,Zhang:2003wk,Majumder:2009ge}. In the above equation, $z$ and $k_\perp$ are the fractional energy and transverse momentum of an emitted gluon relative to its parent parton, $t$ denotes time, $\delta^{ag}$ is inserted to avoid double-counting the $g\rightarrow gg$ rate from its splitting function.

The strong coupling constant $\alpha_\mathrm{s}$ is treated as a model parameter. It directly enters the matrix elements of the elastic scattering process, and enters the medium-induced gluon spectrum via the jet quenching parameter $\hat{q}$, which is defined as the squared transverse-momentum broadening of the jet parton per unit time and can be evaluated using Eq.~(\ref{eq:rate}) by including a factor of $p_\perp^2=[\vec{p}_c-(\vec{p}_c\cdot\hat{p}_a)\hat{p}_a]^2$ in its integrand. To take into account non-perturbative effects on scatterings between low-energy jet partons and the medium, we apply a momentum-dependent $K_p$ factor, $K_p = 1 + A_p \mathrm{exp}(1-|\vec{p}|^2/2\sigma_p^2)$, to enhance $\hat{q}$ at low momentum. The amplitude and width parameters are tuned to be $A_p$ = 5 and $\sigma_p$ = 5 GeV based on the nuclear modification data of heavy-flavor mesons at low transverse momenta~\cite{Cao:2016gvr}.

The LBT model tracks the final states of not only the jet partons generated by the Pythia vacuum shower---$c$ in Eq.~(\ref{eq:rate}), but also thermal partons scattered out of the medium background---$d$ (named as ``recoil" partons) and the particle holes left inside the medium---$b$ (named as ``negative" partons). Recoil partons can rescatter with the medium in the same way as jet partons do. Recoil and negative partons constitute jet-induced medium excitation, or medium response, in LBT. The virtuality scales of vacuum shower partons are held at $Q_\mathrm{M}$ as they propagate through the medium, while medium-induced gluons, recoil and negative partons are put on mass shells when produced. For brevity, we call all non-negative partons ``positive partons.'' As these partons exit the QGP medium ($T<T_\mathrm{c}=165$~MeV), they are reconnected into color-singlet strings and transferred back to Pythia. This is done by minimizing the distance $\Delta R = \sqrt{(\Delta \eta)^2+(\Delta \phi)^2}$ between neighboring partons in the momentum space, where $\eta$ and $\phi$ denote pseudorapidity and azimuthal angle, respectively~\cite{Zhao:2020wcd,Zhao:2021vmu}. In Pythia, the vacuum parton shower resumes and takes the virtuality scales of all partons down to $Q_\mathrm{h}$. The subsequent hadronization and particle decays are also performed by Pythia. We conduct string connection and hadronization separately for positive and negative partons, and subtract the contribution of the negative particles from that of the positive ones in all jet observables.

\begin{figure}[tb]
\centering
\includegraphics[width=0.85\linewidth]{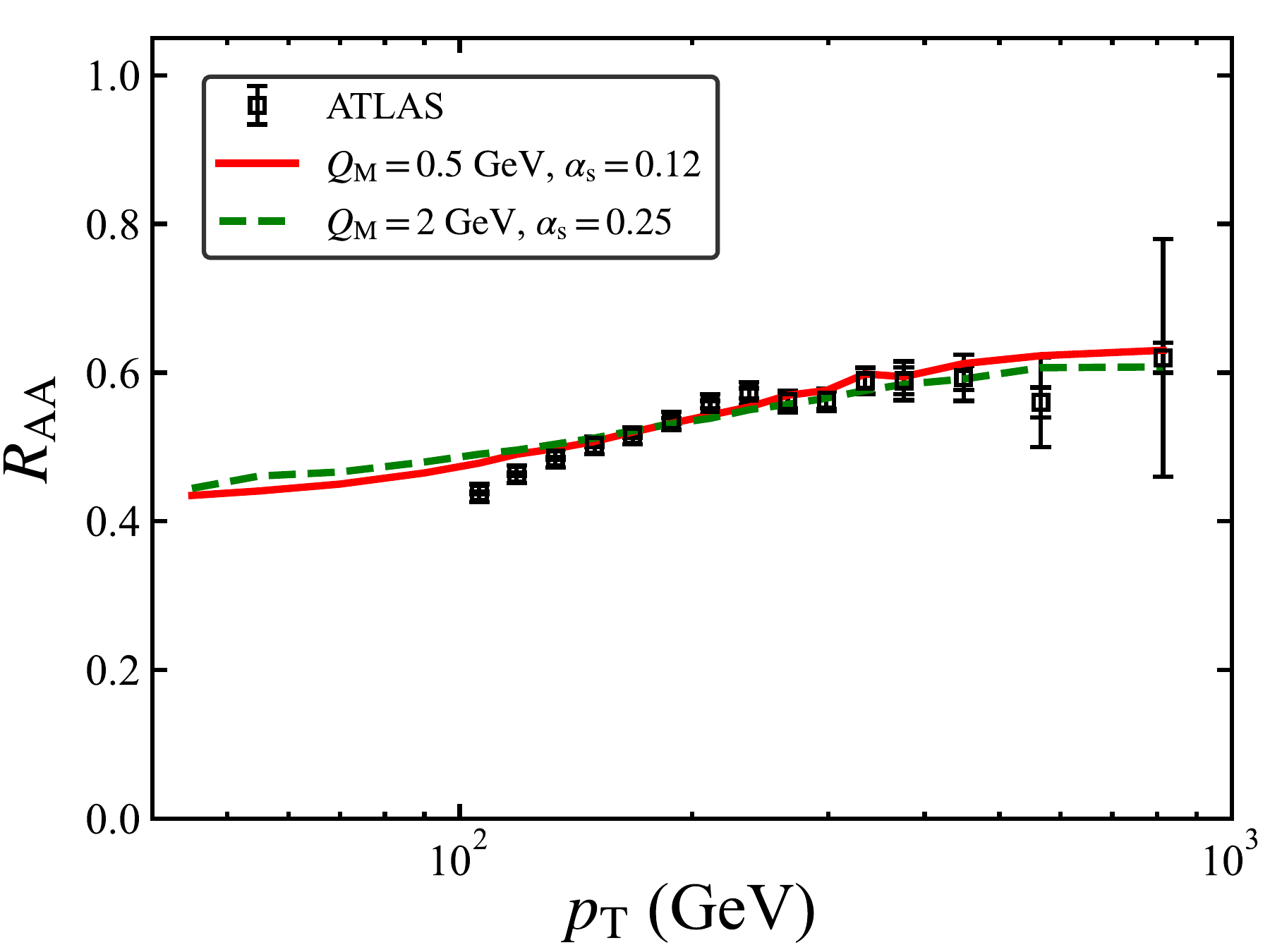}
\caption{(Color online) The nuclear modification factor of inclusive jets in 0--10\% $\mathrm{Pb}+\mathrm{Pb}$ collisions at $\sqrt{s_\mathrm{NN}}=5.02$~TeV, compared between using different medium scales ($Q_{\mathrm{M}}$). The ATLAS data~\cite{ATLAS:2018gwx} are shown for comparison.
}
\label{fig_ATLAS_jet_RAA}
\end{figure}

In $p+p$ collisions, jets are reconstructed using the FASTJET package~\cite{Cacciari:2011ma} with the anti-$k_{\mathrm{T}}$ algorithm and the $E$-scheme. In $\mathrm{A}+\mathrm{A}$ collisions, the $E$-scheme Recombiner in FASTJET is modified such that the four-momenta of negative particles are subtracted from those of positive particles~\cite{He:2018xjv}. Shown in Fig.~\ref{fig_ATLAS_jet_RAA} is the nuclear modification factor ($R_\mathrm{AA}$) of inclusive jets with cone size $R=0.4$ in 0--10\% $\mathrm{Pb}+\mathrm{Pb}$ collisions at $\sqrt{s_\mathrm{NN}}=5.02$~TeV. The $R_\mathrm{AA}$ factor is defined as the ratio of the binary-collision-number-scaled jet spectrum in $\mathrm{A}+\mathrm{A}$ collisions to that in $p+p$ collisions. We present calculations using two different values of $Q_\mathrm{M}$, 0.5~GeV and 2~GeV, the former corresponding to our earlier model setup in which jet partons evolve directly down to the hadronization scale via Pythia vacuum shower before undergoing in-medium transport in LBT. As seen in the figure, when a higher $Q_\mathrm{M}$ is taken, a larger value of $\alpha_\mathrm{s}$ is needed by the LBT model to describe the jet $R_\mathrm{AA}$ data: $\alpha_\mathrm{s} = 0.12$ for $Q_\mathrm{M}=0.5$~GeV and $\alpha_\mathrm{s} = 0.25$ for $Q_\mathrm{M}=2$~GeV. This is because as $Q_{\mathrm{M}}$ increases, the first stage of vacuum parton shower stops earlier, leading to fewer jet partons entering the LBT model. Under the assumption that these jet partons interact with the medium independently, this reduces the jet energy loss and requires a larger $\alpha_\mathrm{s}$ to re-fit the jet $R_\mathrm{AA}$ data. The jet $R_\mathrm{AA}$ data alone do not constrain the transition scale $Q_\mathrm{M}$ between the vacuum parton shower and the in-medium parton transport. With the $\alpha_\mathrm{s}$ parameter properly adjusted, $Q_\mathrm{M}=0.5$~GeV and 2~GeV can both provide results consistent with the ATLAS measurement~\cite{ATLAS:2018gwx}.

\section{Nuclear modification of the jet EEC}
\label{sec:Results}

\begin{figure*}[tb]
\includegraphics[width=0.4\linewidth]{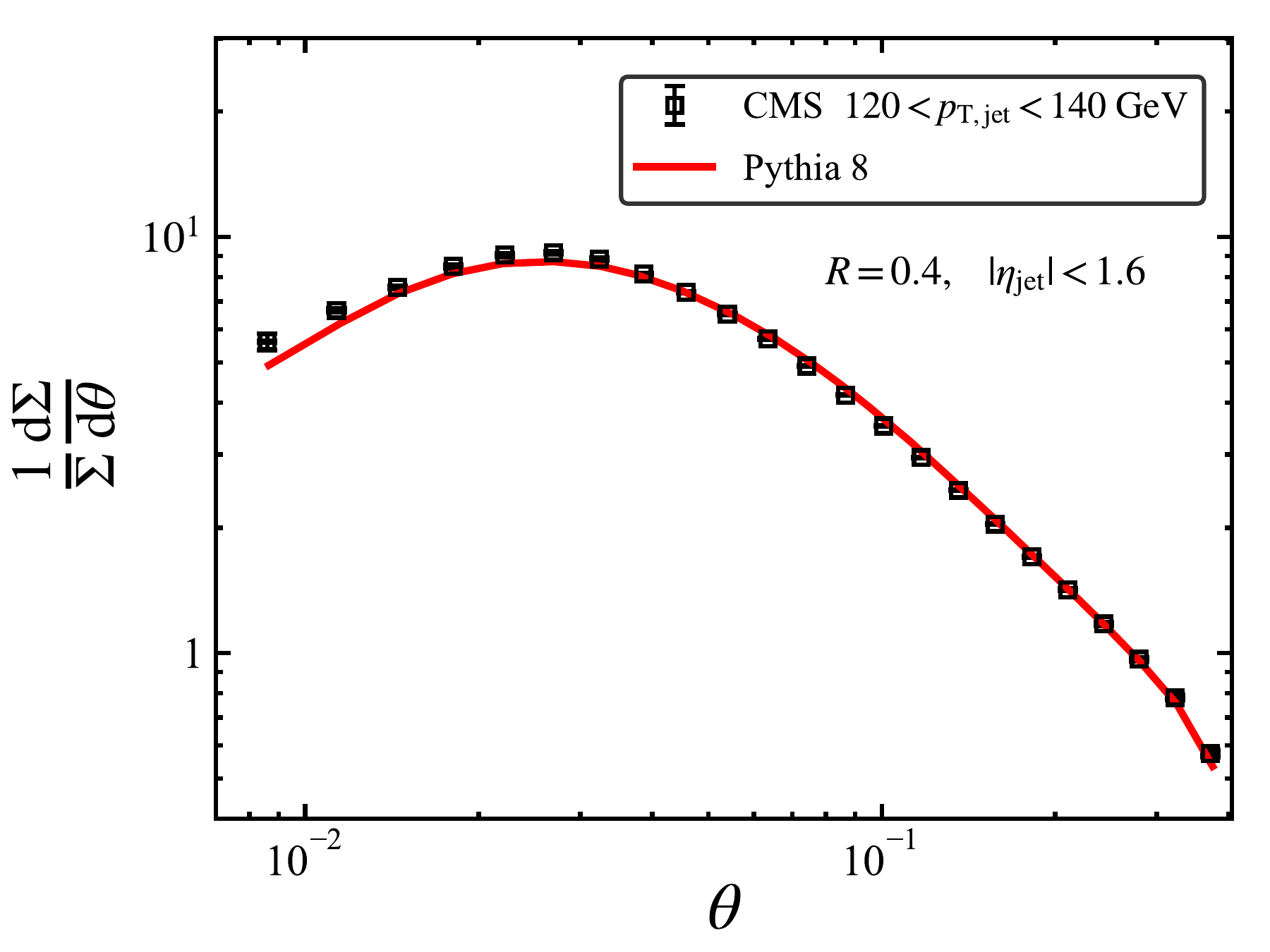}
\hspace{30pt}
\includegraphics[width=0.4\linewidth]{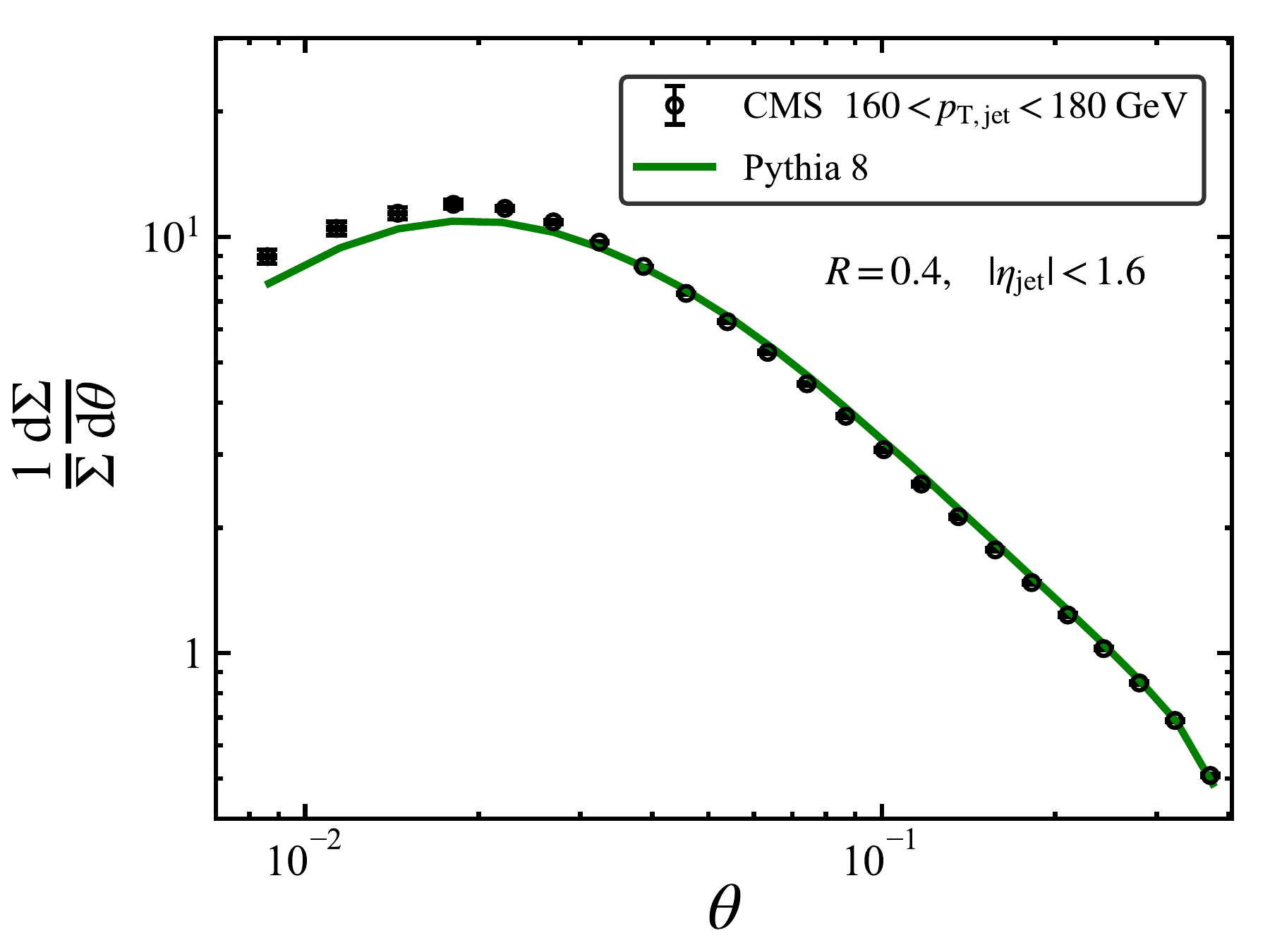}
\caption{(Color online) Angular distribution of the self-normalized EEC ($1/\Sigma\, d\Sigma/d\theta$) for inclusive jets with cone size $R =0.4$ in $p + p$ collisions at $\sqrt{s_{\mathrm{NN}}} = 5.02$~TeV, for two $p_{\mathrm{T,jet}}$ ranges: the left panel for (120,140)~GeV and the right for (160,180)~GeV. The CMS data on the inclusive jet EEC~\cite{CMS:2025ydi} are shown for comparison.
} \label{fig_CMS_pp}
\end{figure*}

\begin{figure*}[tb]
\includegraphics[width=0.4\linewidth]{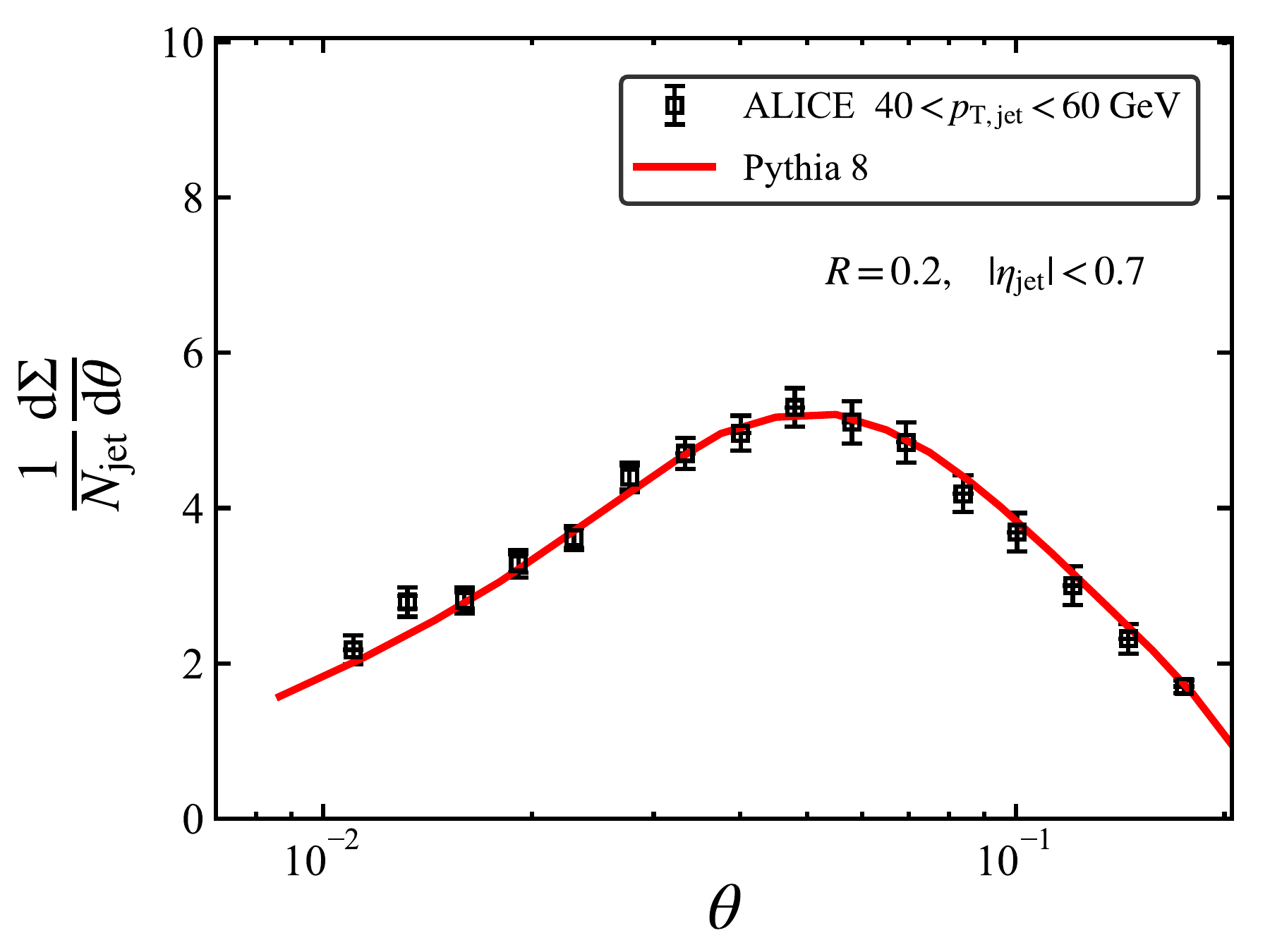}
\hspace{30pt}
\includegraphics[width=0.4\linewidth]{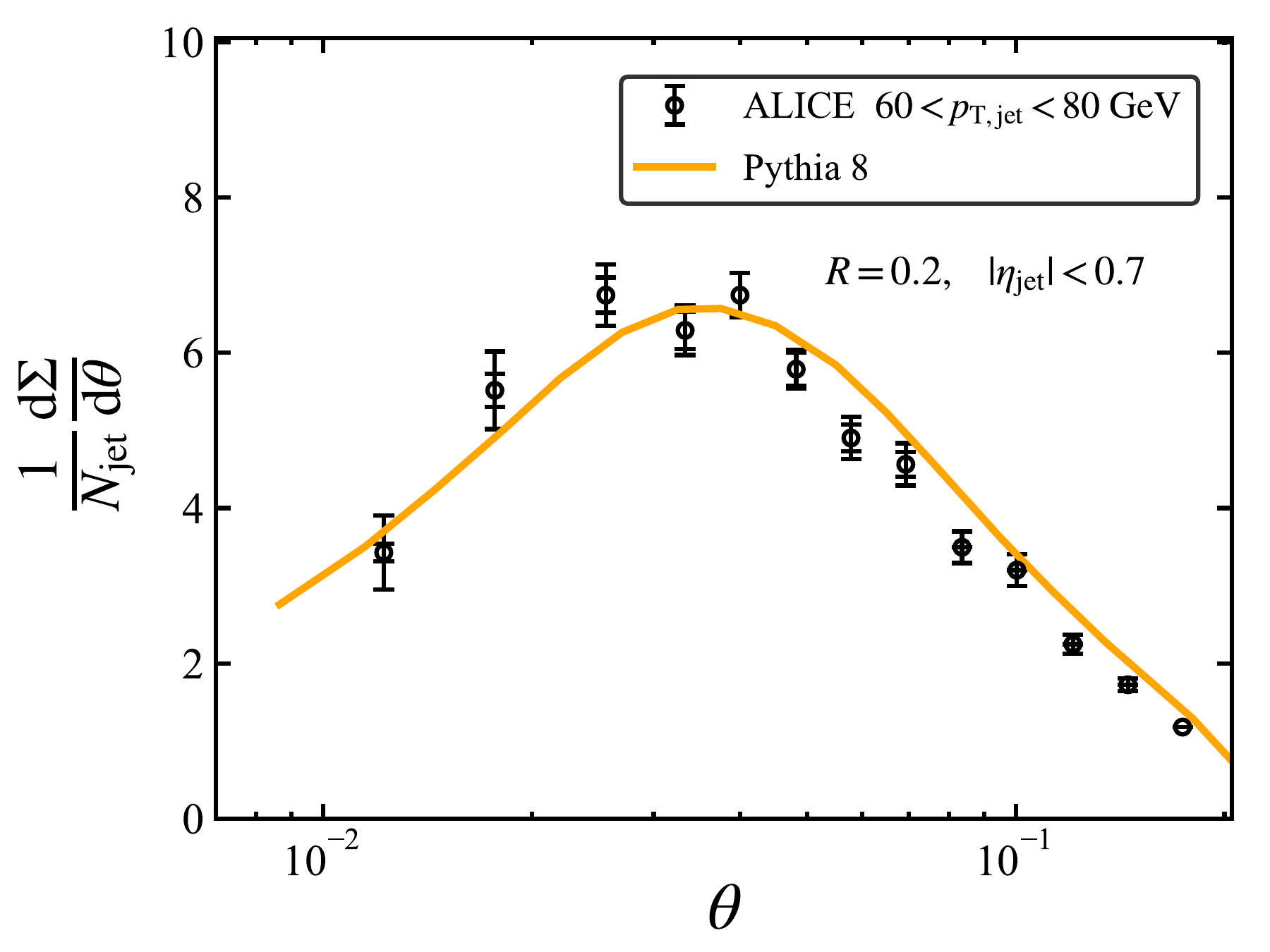}
\includegraphics[width=0.4\linewidth]{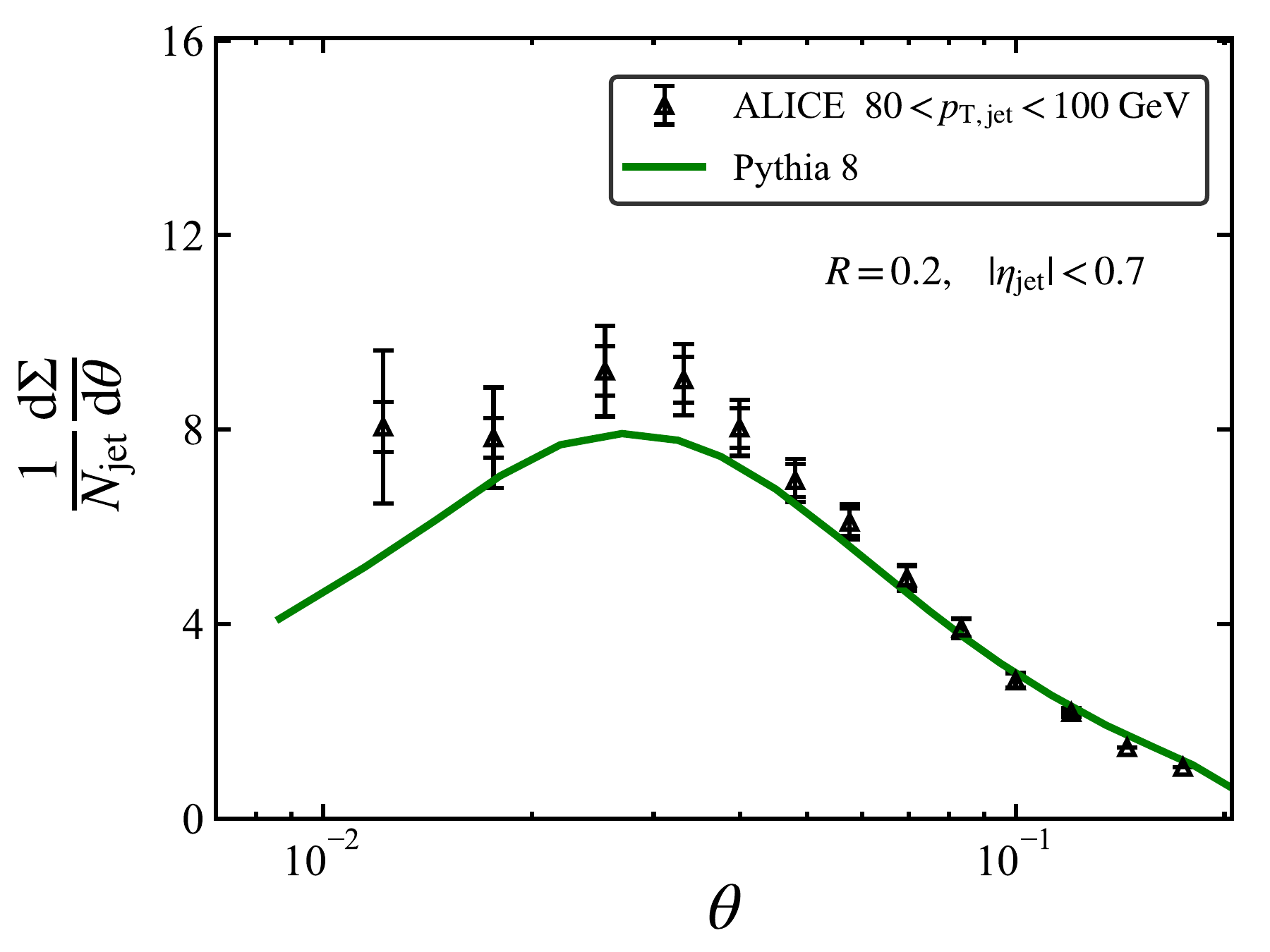}
\hspace{30pt}
\includegraphics[width=0.4\linewidth]{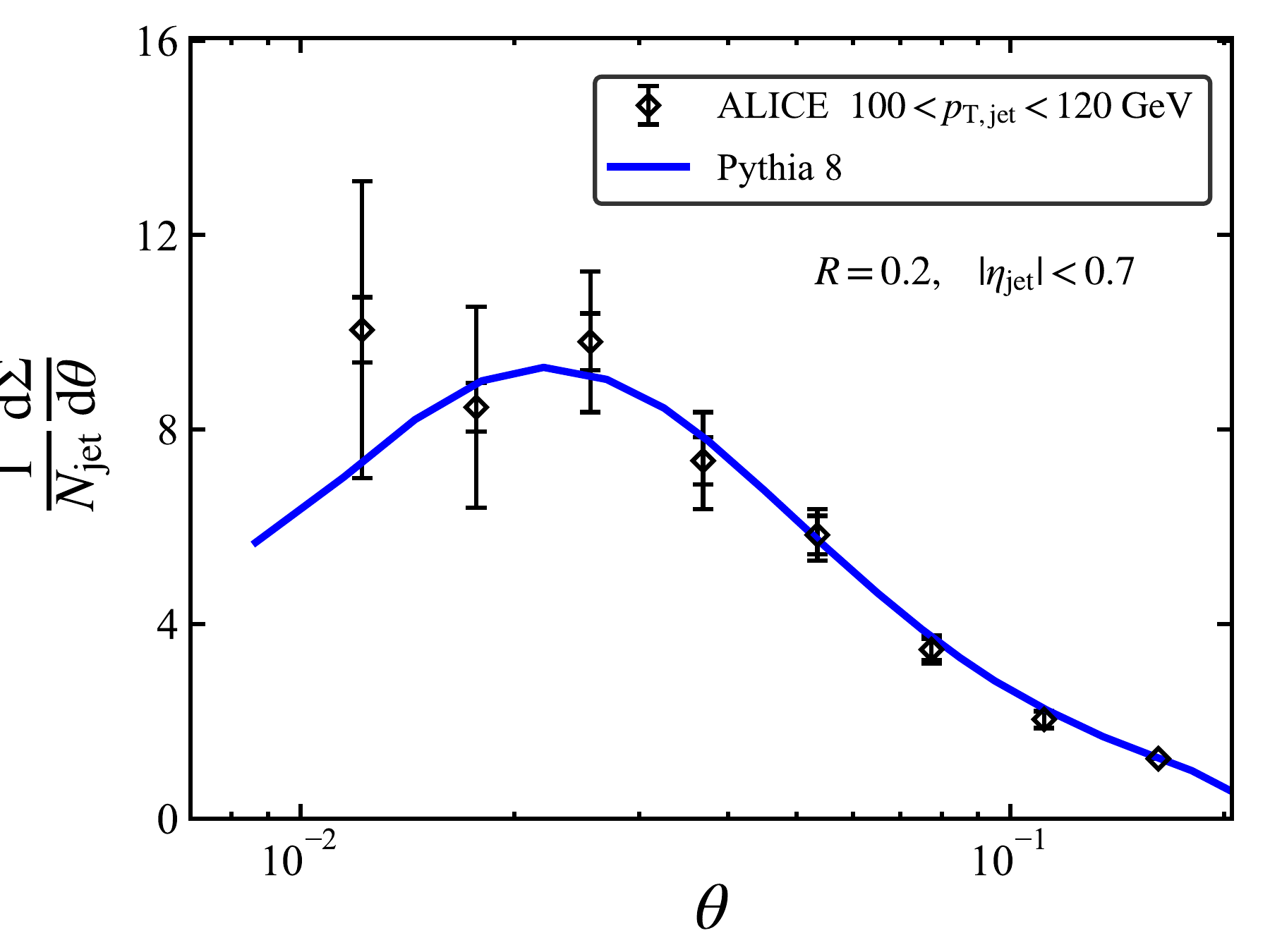}
\caption{(Color online) Angular distribution of the EEC normalized per jet ($1/N_{\mathrm{jet}}\, d\Sigma/d\theta$) for charged hadron jets with cone size $R =0.2$ in $p + p$ collisions at $\sqrt{s_{\mathrm{NN}}} = 5.02$~TeV, for four $p_{\mathrm{T,jet}}$ ranges: the upper left panel for (40,60)~GeV, the upper right for (60,80)~GeV, the lower left for (80,100)~GeV, and the lower right for (100,120)~GeV. The ALICE data on the charged hadron jet EEC~\cite{ALICE:2024dfl} are shown for comparison.
} \label{fig_ALICE_pp}
\end{figure*}

\begin{figure*}[tb]
\includegraphics[width=0.4\linewidth]{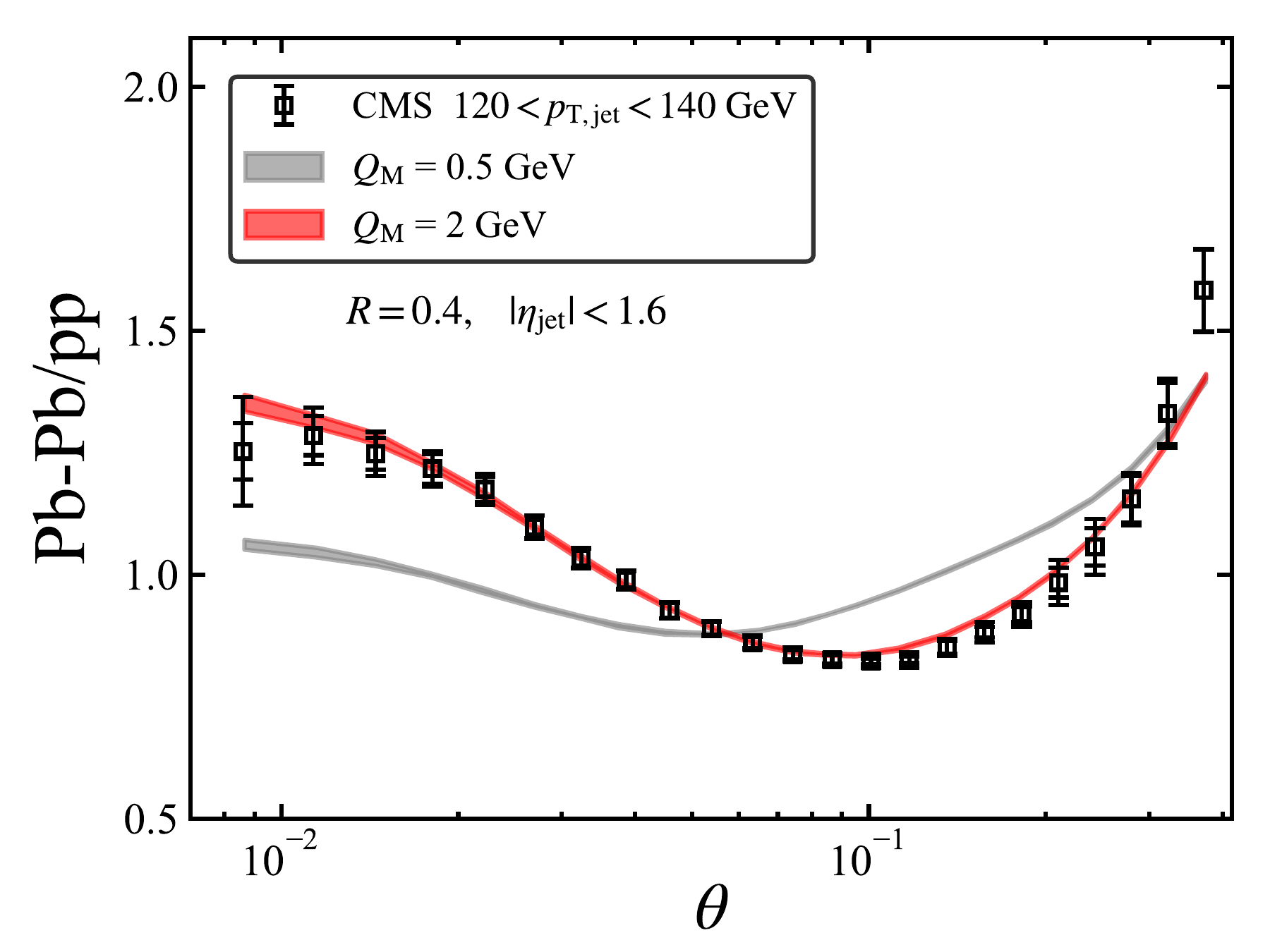}
\hspace{30pt}
\includegraphics[width=0.4\linewidth]{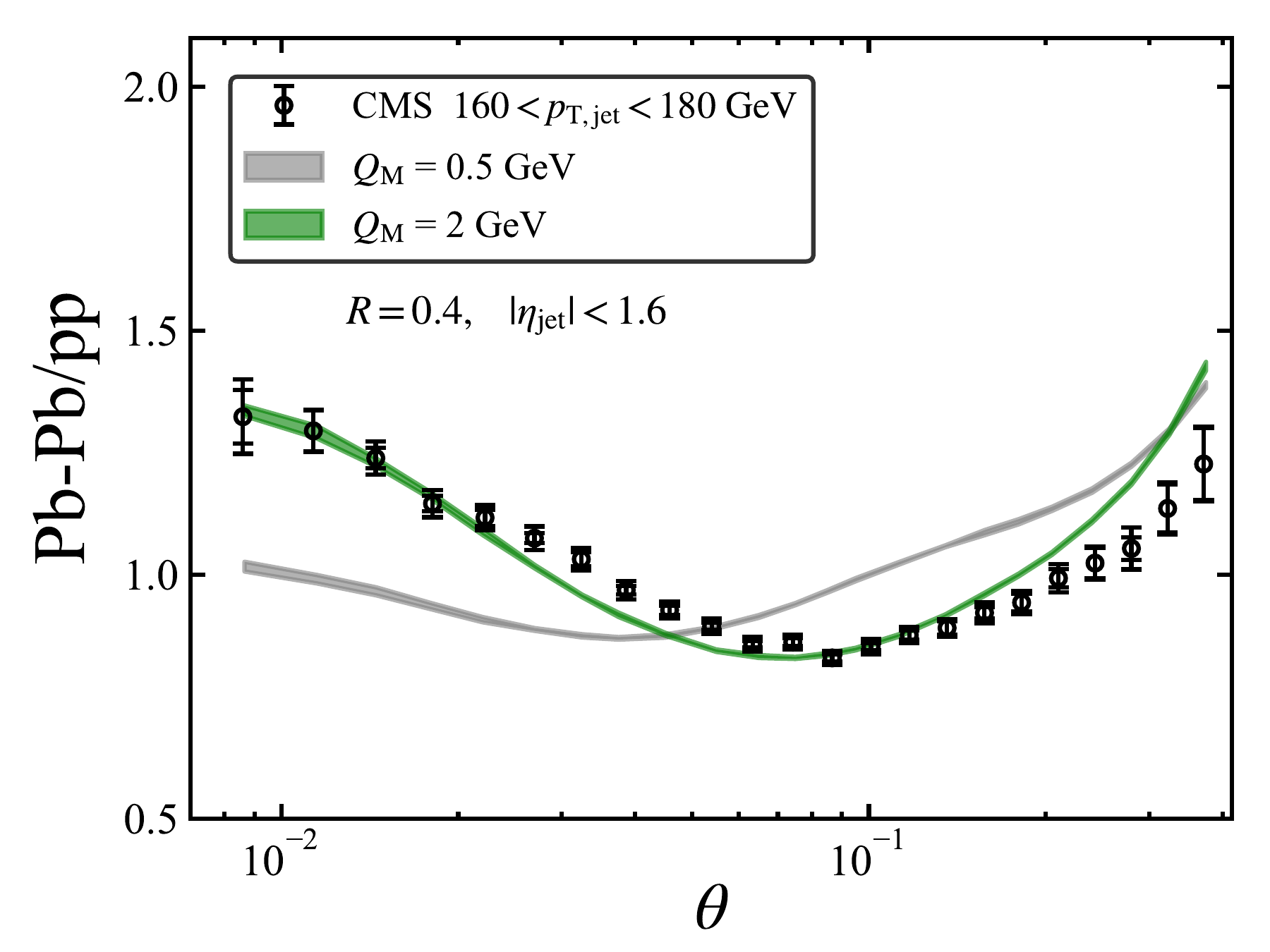}
\caption{(Color online) Ratio of self-normalized EEC distributions for inclusive jets in 0--10\% $\mathrm{Pb}+\mathrm{Pb}$ collisions to those in $p+p$ collisions at $\sqrt{s_{\mathrm{NN}}} = 5.02$~TeV, for two $p_{\mathrm{T,jet}}$ intervals: the left panel for (120,140)~GeV and the right for (160,180)~GeV. The CMS data on the inclusive jet EEC~\cite{CMS:2025ydi} are shown for comparison.
} \label{fig_CMS_PbPb2pp}
\end{figure*}

To study the nuclear modification of the jet EEC in heavy-ion collisions, we start with validating its vacuum baseline from Pythia simulation against the CMS and ALICE data in $p+p$ collisions, covering different jet axis definitions, jet cone sizes, and jet transverse momenta. The default tune of Pythia 8 is used for simulation. 

In Fig.~\ref{fig_CMS_pp}, we show the self-normalized EEC spectrum, $1/\Sigma\, d\Sigma/d\theta$, as a function of the angular separation ($\theta$) for inclusive full jets in $p+p$ collisions at $\sqrt{s_{\mathrm{NN}}} = 5.02$~TeV, compared to the CMS data using the same definition~\cite{CMS:2025ydi}. The inclusive full jets are first clustered using the $E$-scheme combination rule with a cone size of $R$ = 0.4 and within the pseudorapidity range $|\eta_{\mathrm{jet}}|<1.6$. Jet constituents are then reclustered using the winner-takes-all (WTA) combination rules~\cite{Bertolini:2013iqa} to define the WTA jet axis. Charged hadrons with $p_{\mathrm{T,ch}} > 1$~GeV and within $R = 0.4$ from the WTA jet axis are selected to calculate the jet EEC, where the angular separation is defined as $\theta=\sqrt{(\eta_{\mathrm{jet}}-\eta_h)^2+(\phi_{\mathrm{jet}}-\phi_h)^2}$, with $\eta$ and $\phi$ the pseudorapidity and azimuthal angle, respectively. The self-normalized EEC spectrum is defined as
\begin{equation}
\label{eq:def_CMS_EEC}
\frac{1}{\Sigma} \frac{d\Sigma}{d\theta} = \frac{1}{W_{\mathrm{pairs}}} \frac{1}{\Delta\theta} \sum_{\mathrm{jets}}
\sum_{\substack{i,j\in \mathrm{jet} \\ |\theta_{ij}-\theta|< \frac{\Delta\theta}{2}}} p_{\mathrm{T},i}\, p_{\mathrm{T},j},
\end{equation}
in which $i$ and $j$ label a pair of charged hadrons with transverse momenta $p_{\mathrm{T},i}$ and $p_{\mathrm{T},j}$ and relative angular distance $\theta_{ij}=\sqrt{(\eta_{h,i}-\eta_{h,j})^2+(\phi_{h,i}-\phi_{h,j})^2}$. This calculation uses $p_{\mathrm{T},i} p_{\mathrm{T},j}$ as the energy weighting factor and sums over all jets in a given kinematic region and over all qualified hadron pairs inside each jet. The normalization factor $W_{\mathrm{pairs}}$ ensures the integral of the EEC distribution in the analysis region is unity. As shown in Fig.~\ref{fig_CMS_pp}, the Pythia simulation provides a good description of the CMS data on these self-normalized EEC spectra~\cite{CMS:2025ydi}, the left panel for jets within 120 $< p_{\mathrm{T,jet}} <140$~GeV, and the right panel for jets within 160 $< p_{\mathrm{T,jet}} < 180$~GeV.

In Fig.~\ref{fig_ALICE_pp}, we show the EEC spectrum normalized per jet, $1/N_{\mathrm{jet}}\, d\Sigma/d\theta$, as a function of the angular separation ($\theta$) for charged hadron jets in $p+p$ collisions at $\sqrt{s_{\mathrm{NN}}}= 5.02$~TeV, compared to the ALICE data using the same definition~\cite{ALICE:2024dfl}. Charged hadron jets are clustered using the $E$-scheme combination rule with a cone size of $R= 0.2$ and within the pseudorapidity range $|\eta_{\mathrm{jet}}|< 0.7$. Charged hadrons with $p_{\mathrm{T,ch}} > 1$~GeV are used to calculate the jet EEC distribution as
\begin{equation}
\label{eq:def_ALICE_EEC}
\frac{1}{N_{\mathrm{jet}}} \frac{d\Sigma}{d\theta} = \frac{1}{N_{\mathrm{jet}}} \frac{1}{\Delta\theta} \sum_{\mathrm{jets}}
\sum_{\substack{i,j\in \mathrm{jet} \\ |\theta_{ij}-\theta|< \frac{\Delta\theta}{2}}} \frac{p_{\mathrm{T},i}\, p_{\mathrm{T},j}}{p_{\mathrm{T,jet}}^{2}}.
\end{equation}
In contrast to the CMS analysis, the ALICE analysis uses $p_{\mathrm{T},i}p_{\mathrm{T},j} / p_{\mathrm{T,jet}}^{2}$ as the energy weighting factor and normalizes the EEC by the number of charged-particle jets in a given kinematic region. In the figure, we present the EEC distributions of jets within four $p_\mathrm{T}$ intervals: 40 $< p_{\mathrm{T,jet}} <$ 60 GeV (upper left panel), 60 $< p_{\mathrm{T,jet}} <$ 80 GeV (upper right panel), 80 $< p_{\mathrm{T,jet}} < 100$~GeV (lower left panel), and $100 < p_{\mathrm{T,jet}} < 120$~GeV (lower right panel). Across these intervals, the Pythia simulation provides a good description of the ALICE data~\cite{ALICE:2024dfl}. As $p_\mathrm{T,jet}$ increases, the peak ($\theta_\mathrm{peak}$) of the jet EEC shifts toward smaller angles. Since the peak of the jet EEC characterizes the transition between the free-quark and hadron states in $p+p$ collisions, results here imply a fixed hadronization scale $p_\mathrm{T,jet} \theta_\mathrm{peak} \sim 2$~GeV for jets. We have verified that, within the same $p_\mathrm{T,jet}$ interval, jets reconstructed with $R=0.2$ and $R=0.4$ have the same $\theta_\mathrm{peak}$, and thus the same hadronization scale. The value of $p_\mathrm{T,jet} \theta_\mathrm{peak}$ estimated from Fig.~\ref{fig_CMS_pp} is about 3~GeV, larger than that estimated from Fig.~\ref{fig_ALICE_pp}. This difference results from the use of the full jet transverse momentum in the CMS analysis while the use of the charged hadron jet transverse momentum in the ALICE analysis. The latter is about 2/3 of the former for a given jet.

Based on the $p+p$ baselines above, we further investigate the nuclear modification of the jet EEC in $\mathrm{A}+\mathrm{A}$ collisions. In the LBT-based jet-quenching framework, the output of $\mathrm{A}+\mathrm{A}$ collision events contains both positive and negative particles. To be consistent with the EEC analysis at CMS, we modify the WTA scheme so that the negative particles' contribution is subtracted from the positive particles' contribution when determining the WTA jet axis in $\mathrm{A}+\mathrm{A}$ collisions.
The EEC of medium modified jets is further evaluated as $\langle \mathrm{EEC}_{\mathrm{pp}}+\mathrm{EEC}_{\mathrm{nn}}-\mathrm{EEC}_{\mathrm{pn}} \rangle$, with subscript ``p" and ``n" denoting positive and negative particles, respectively. This procedure has been described in detail in Refs.~\cite{Yang:2023dwc,Xing:2024yrb,Yang:2026bsk}.

Using the two parameter sets calibrated in Fig.~\ref{fig_ATLAS_jet_RAA} according to the inclusive jet $R_\mathrm{AA}$, we calculate the nuclear modification factor ($\mathrm{Pb}+\mathrm{Pb}$-to-$p+p$ ratio) of the self-normalized EEC of inclusive jets in 0--10\% $\mathrm{Pb}+\mathrm{Pb}$ collisions at $\sqrt{s_{\mathrm{NN}}}$ = 5.02 TeV. The results are presented in Fig.~\ref{fig_CMS_PbPb2pp} and compared to the CMS data~\cite{CMS:2025ydi} for two different $p_{\mathrm{T,jet}}$ ranges: $120 < p_{\mathrm{T,jet}} <140$~GeV in the left panel and $160 < p_{\mathrm{T,jet}} < 180$~GeV in the right panel. The shaded bands represent the statistical uncertainty in our simulation. As predicted in our previous study~\cite{Xing:2024yrb}, the nuclear modification of the jet EEC exhibits a non-monotonic structure: suppression at intermediate angles and enhancement at small and large angles. At intermediate angles, the ratio is reduced by the depletion of shower fragments caused by parton energy loss inside the QGP. At small angles, the enhancement is associated with both the selection bias and the change in the quark-to-gluon jet fraction~\cite{Apolinario:2025vtx}. At large angles, the enhancement is driven by medium-induced radiation and medium response, with a more prominent contribution from the latter, which transports part of the jet energy toward larger angles. These features are qualitatively the same in the results obtained with the two parameter sets. However, as we use a higher vacuum-to-medium transition scale $Q_\mathrm{M}$, the onset of the suppression moves to a larger $\theta$ region, which is favored by the experimental data.

\begin{figure}[tbp!]
\centering
\includegraphics[width=0.85\linewidth]{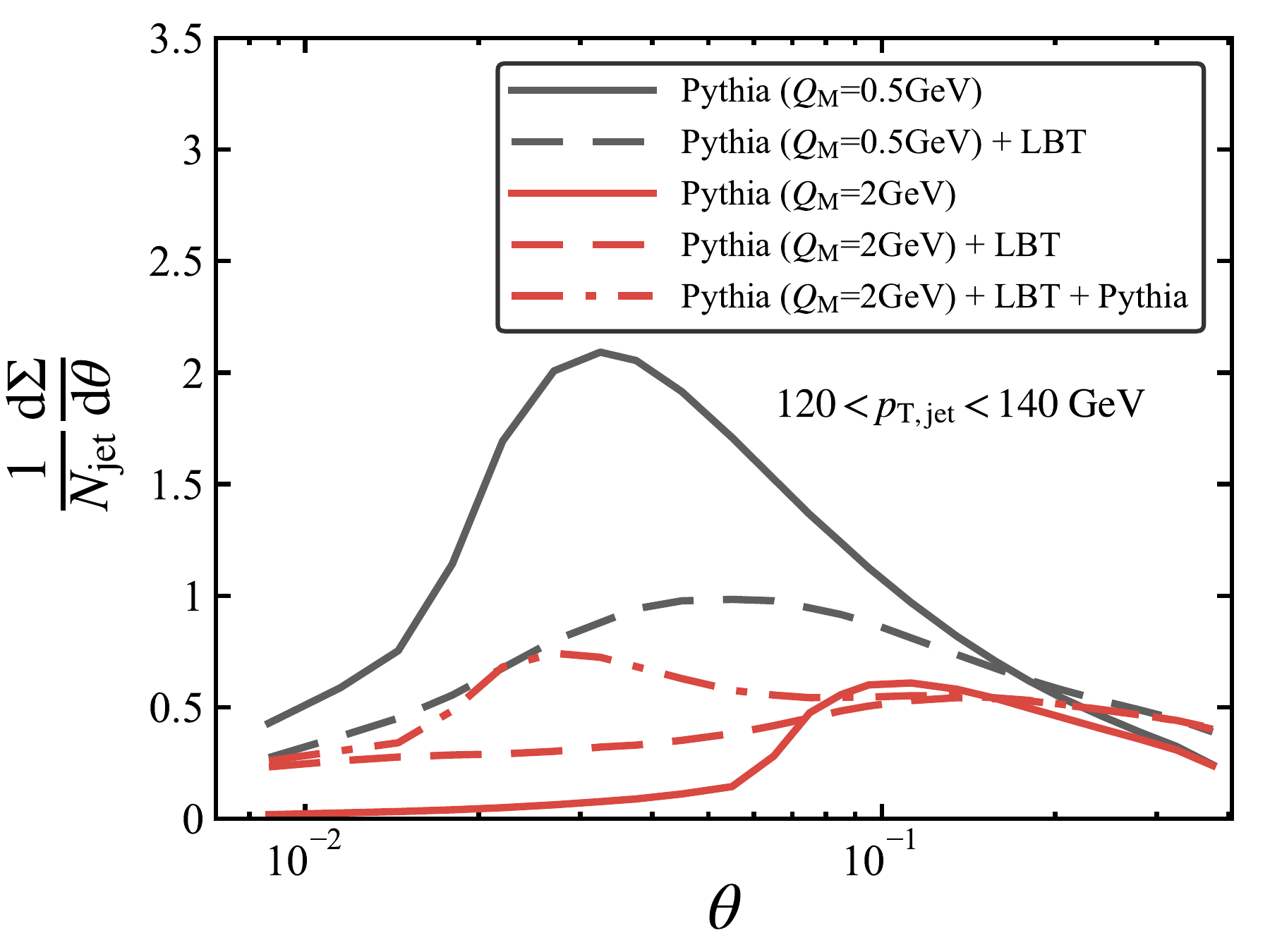}
\caption{(Color online) The partonic jet EEC, normalized per jet, evaluated at different stages of jet evolution and compared between different transition scales between the vacuum parton shower and the in-medium parton transport.}
\label{fig_partonic_EEC}
\end{figure}

To understand the dependence of the jet EEC on $Q_\mathrm{M}$, in Fig.~\ref{fig_partonic_EEC}, we investigate the EECs of partonic jets at different stages of their evolution, and compare results obtained using the two parameter sets. These partonic jet EECs are analyzed using the same CMS method applied to hadronic jets, except that we normalize the EEC to per jet for a better illustration of jet evolution. The results are shown for jets with $120 < p_{\mathrm{T,jet}} < 140~\mathrm{GeV}$. When a higher $Q_\mathrm{M}$ is applied, the first stage of Pythia vacuum showers stops earlier, producing far fewer jet partons. The reduction in the number of parton pairs is more prominent at smaller $\theta$ because the truncated vacuum splittings at low virtuality scales (below $Q_\mathrm{M}$) correspond to small splitting angles. This is why the red solid curve is below the black solid curve, and appears to peak at a larger $\theta$ than the black solid curve. Comparing the dashed and solid curves, we see that jet-medium interactions within LBT yield a suppression of EEC at intermediate $\theta$ due to parton energy loss and an enhancement at large $\theta$ due to medium response. In addition, since medium-induced gluon emissions in LBT concentrate around the forward directions of their parent partons, they enhance the jet EEC at small $\theta$. This enhancement is obvious for the $Q_\mathrm{M}=2$~GeV case (red dashed {\it vs.} solid curves). In contrast, for the $Q_\mathrm{M}=0.5$~GeV case in which the small-angle region is already filled with the vacuum shower partons, this enhancement is offset by the energy loss effect of the vacuum shower partons (black dashed {\it vs.} solid curves). For $Q_\mathrm{M}=2$~GeV, after jet partons exit the QGP, the second stage of Pythia vacuum showers below $Q_\mathrm{M}$ further generates small-angle splittings which enhance the jet EEC at small $\theta$ (red dash-dotted {\it vs.} dashed lines). Overall, the final-state jet EEC in $\mathrm{A}+\mathrm{A}$ collisions for $Q_\mathrm{M}=2$~GeV (red dash-dotted curve) is below that for $Q_\mathrm{M}=0.5$~GeV (black dashed curve), especially at $\theta\sim 0.1$. When the jet EEC is presented in a self-normalized form, as used by the CMS analysis, we observe in Fig.~\ref{fig_CMS_PbPb2pp} that results obtained with $Q_\mathrm{M}=2$~GeV are smaller than those with $Q_\mathrm{M}=0.5$~GeV at $\theta\sim 0.1$, but larger at small and large angles.

Results here suggest that the jet EEC is sensitive to the transition scale between the vacuum parton shower and the in-medium parton transport, which cannot be uniquely constrained by the jet $R_\mathrm{AA}$ alone. By using $Q_{\mathrm{M}}= 2$~GeV and $\alpha_\mathrm{s}=0.25$, our model can provide a satisfactory description of the jet EEC measured by the CMS collaboration. The residual overestimation at large $\theta$ for the high $p_{\mathrm{T,jet}}$ range, $160 < p_{\mathrm{T,jet}} < 180$~GeV, can result from our perturbative treatment of medium response within the LBT model. A detailed comparison to the hydrodynamic treatment of medium response implemented in the CoLBT-hydro model~\cite{Yang:2026bsk} is required in our future work to address this discrepancy.

\begin{figure*}[tb]
\includegraphics[width=0.4\linewidth]{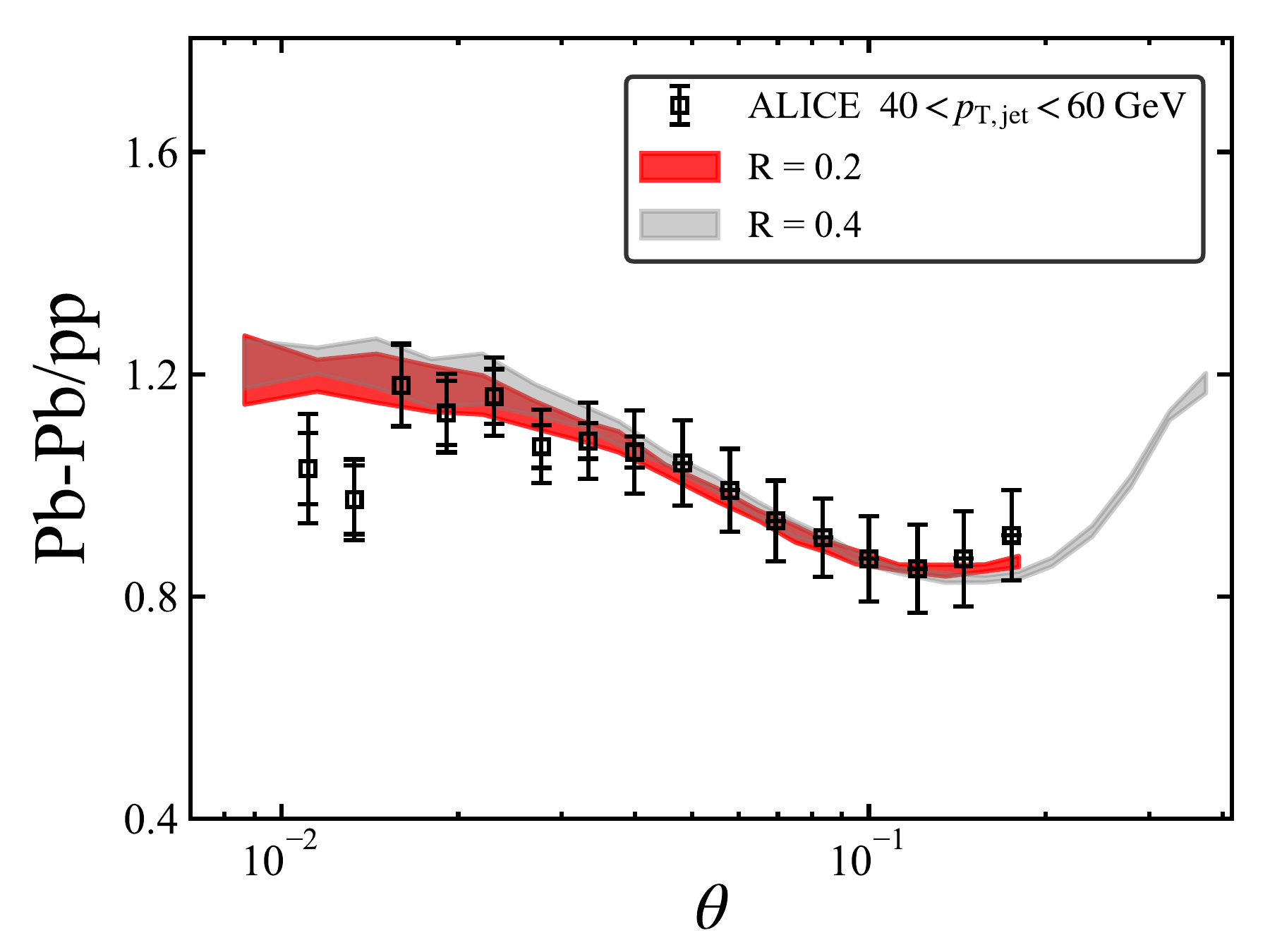}
\hspace{30pt}
\includegraphics[width=0.4\linewidth]{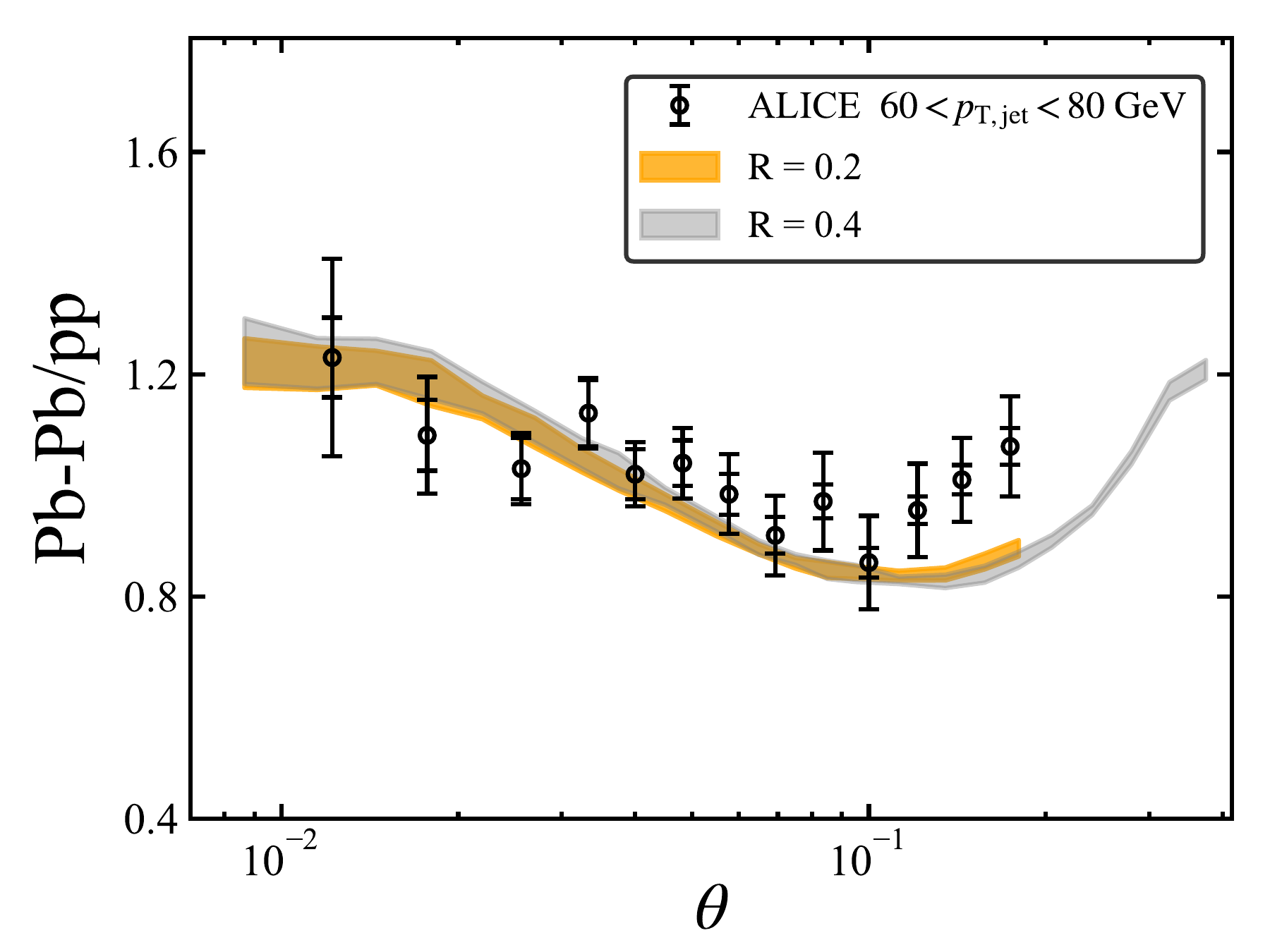}
\includegraphics[width=0.4\linewidth]{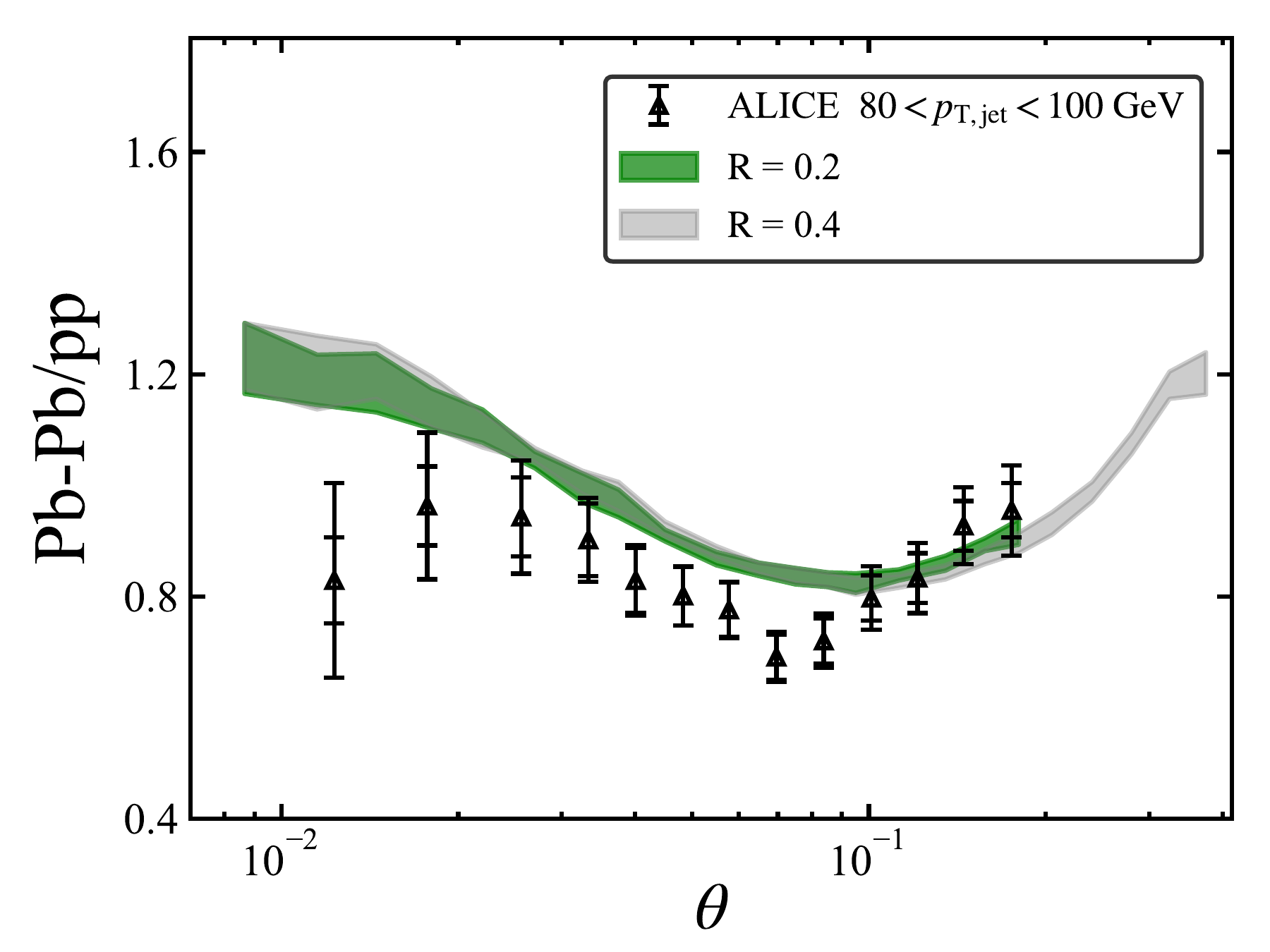}
\hspace{30pt}
\includegraphics[width=0.4\linewidth]{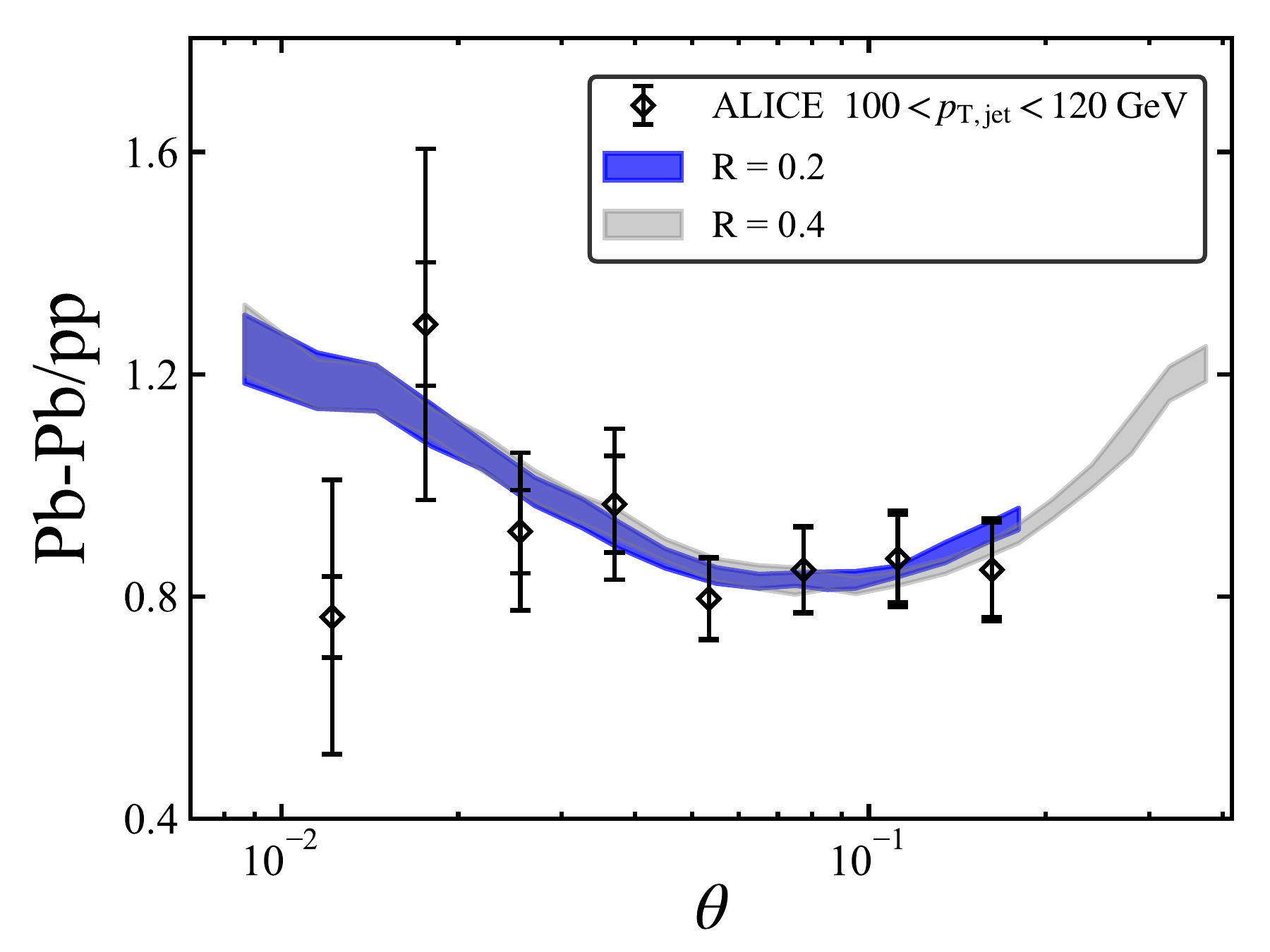}
\caption{(Color online) Nuclear modification of the charged hadron jet EEC, normalized per jet, in 0--10\% $\mathrm{Pb}+\mathrm{Pb}$ collisions at $\sqrt{s_{\mathrm{NN}}} = 5.02$~TeV, compared to the ALICE data~\cite{Rai:2025qmEEC}, the upper left panel for $p_\mathrm{T,jet}$ within (40,60)~GeV, the upper right for (60,80)~GeV, the lower left for (80,100)~GeV, and the lower right for (100,120)~GeV. 
} \label{fig_ALICE_PbPb2pp}
\end{figure*}

\begin{figure*}[tb]
\includegraphics[width=0.4\linewidth]{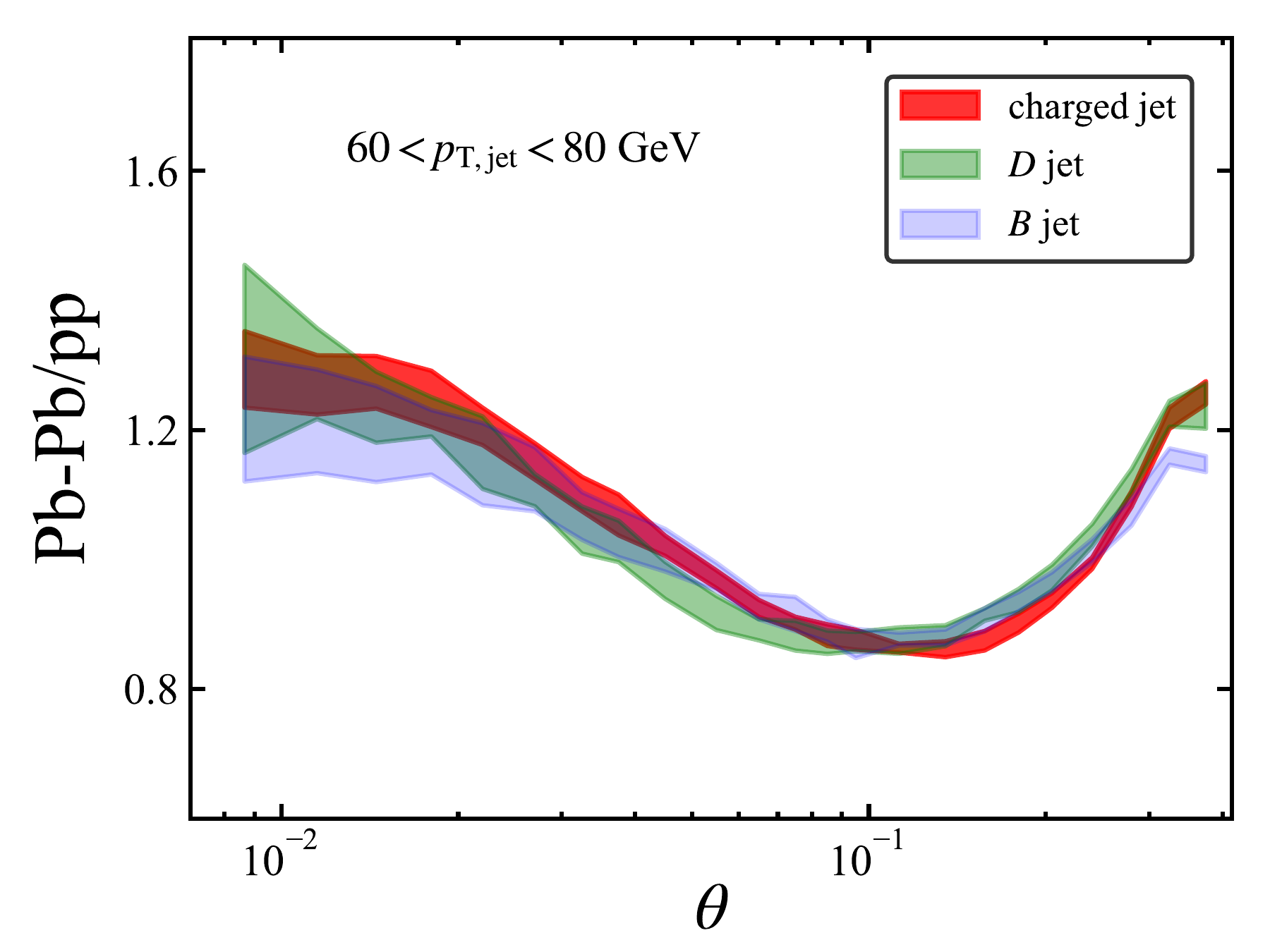}
\hspace{30pt}
\includegraphics[width=0.4\linewidth]{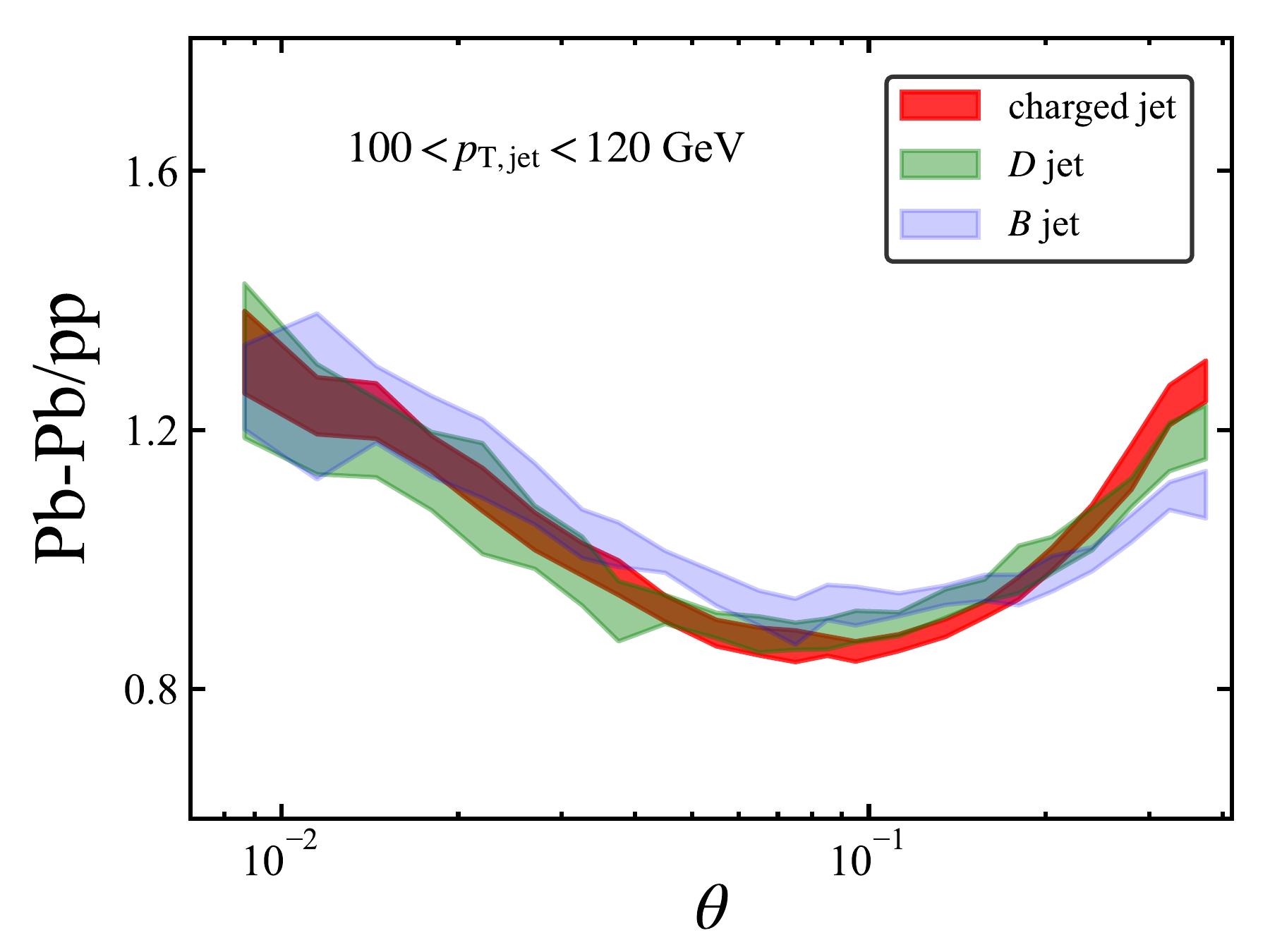}
\caption{(Color online) Nuclear modification of the self-normalized jet EEC, compared between charged hadron jets, $D$-tagged jets, and $B$-tagged jets in 0--10\% $\mathrm{Pb}+\mathrm{Pb}$ collisions at $\sqrt{s_{\mathrm{NN}}} = 5.02$~TeV, the left panel for $p_\mathrm{T,jet}$ within (60,80)~GeV and the right panel for (100,120)~GeV.
} \label{fig_HLflavor_PbPb2pp}
\end{figure*}

In Fig.~\ref{fig_ALICE_PbPb2pp}, we show the nuclear modification factor of charged hadron jets normalized per jet, $1/N_{\mathrm{jet}}\, d\Sigma/d\theta$, in 0--10\% $\mathrm{Pb}+\mathrm{Pb}$ collisions at $\sqrt{s_{\mathrm{NN}}}$ = 5.02 TeV. Results for four different jet transverse momentum intervals, $40 < p_{\mathrm{T,jet}} < 60$~GeV, $60 < p_{\mathrm{T,jet}} < 80 $~GeV, $80< p_{\mathrm{T,jet}} < 100$~GeV, and $100 < p_{\mathrm{T,jet}} <120$~GeV, are presented in the four panels separately and compared to the ALICE data~\cite{Rai:2025qmEEC}. In each panel, we provide calculations for two jet radii, $R = 0.2$ and $R = 0.4$. The shaded bands represent the statistical uncertainty. For $R = 0.2$, our model captures the characteristic enhancement at small $\theta$ and suppression at intermediate $\theta$, providing a reasonable description of the ALICE data within different jet $p_{\mathrm{T}}$ ranges. We predict that if $R=0.4$ is used for jet reconstruction and the EEC analysis is extended up to $\theta=0.4$, one should also see a clear enhancement at large $\theta$, which is contributed by medium-induced gluon emission and medium response. This is consistent with the CMS observation for higher $p_{\mathrm{T}}$ jets, as previously seen in Fig.~\ref{fig_CMS_PbPb2pp}. 

The heavy-quark mass introduces an additional intrinsic scale into jet evolution. The mass effect on parton splitting, known as the dead cone effect~\cite{Dokshitzer:2001zm}, has recently been confirmed experimentally in both $p+p$ and $\mathrm{A}+\mathrm{A}$ collisions~\cite{ALICE:2021aqk,CMS:2026adu}. Therefore, it is of particular interest to investigate the imprint of the mass scale on the nuclear modification of the jet EEC. As shown in our earlier work~\cite{Xing:2024yrb}, the overall magnitude of the per-jet EEC strongly depends on the jet flavor due to the dead cone effect. Here, we use the self-normalized EEC to explore how the shape of the medium-modified jet EEC depends on the jet flavor, or the flavor dependence of energy redistribution inside jets over different angular regions. Figure~\ref{fig_HLflavor_PbPb2pp} shows the ratio of the self-normalized EEC ($1/\Sigma\, d\Sigma/d\theta$) in 0--10\% $\mathrm{Pb}+\mathrm{Pb}$ collisions to that in $p+p$ collisions at $\sqrt{s_{\mathrm{NN}}} = 5.02$~TeV, compared between charged hadron jets, $D$-tagged jets and $B$-tagged jets. Jets are reconstructed with a cone size of $R=0.4$ and required to satisfy $|\eta_{\mathrm{jet}}|<0.5$.
The results are shown for two $p_{\mathrm{T}}$ intervals: $60 < p_{\mathrm{T,jet}} < 80$~GeV in the left panel and $100 < p_{\mathrm{T,jet}} <120$~GeV in the right panel. The shapes of these nuclear modification factors are qualitatively the same between light- and heavy-flavor jets. They exhibit an enhancement at small and large $\theta$, together with a suppression at intermediate  $\theta$. Quantitatively, one can observe a flavor hierarchy among the three jet classes at both intermediate and large  $\theta$. At intermediate  $\theta$, the EEC of heavy-flavor jets is less suppressed than that of light-flavor jets, because heavy quarks lose less energy than light-flavor partons and therefore deplete the shower partons less. Meanwhile, the weaker interactions between heavy quarks and the medium induce weaker medium response. Together with the suppressed medium-induced gluon emissions from heavy quarks due to the dead cone effect, the enhancement of EEC at large $\theta$ is weaker for heavy-flavor jets than for light-flavor jets. Conclusions here are in qualitative agreement with our earlier study~\cite{Xing:2024yrb}, in which an earlier version of the LBT model ($Q_\mathrm{M}=Q_\mathrm{h}=0.5$~GeV) was used for simulation and the $\mathrm{AA}-pp$ difference (instead of the $\mathrm{AA}/pp$ ratio) was taken to quantify the medium effect.

\section{Summary}
\label{sec:summary}

We have conducted a systematic study on the nuclear modification of the jet EEC in $\mathrm{Pb}+\mathrm{Pb}$ collisions at $\sqrt{s_{\mathrm{NN}}} = 5.02$~TeV. We have introduced a vacuum-to-medium transition scale $Q_{\mathrm{M}}$ to separate the jet evolution in heavy-ion collisions into three stages: vacuum parton shower from the initial hard collision scale $Q \sim \hat{p}_{\mathrm{T}}^{\mathrm{hard}}$ to $Q_\mathrm{M}$ in Pythia~8, jet transport inside the QGP in LBT, and vacuum parton shower from $Q_\mathrm{M}$ to the hadronization scale $Q_{\mathrm{h}} = 0.5$~GeV followed by the Lund string fragmentation in Pythia~8. Using this updated framework, we have found that varying $Q_\mathrm{M}$ changes the relative contributions of vacuum parton shower and in-medium parton transport, leading to different values of the medium modification factor of the jet EEC. At a fixed jet $R_\mathrm{AA}$, using $Q_\mathrm{M}=2$~GeV significantly improves the model description of the jet EEC relative to the earlier setup with $Q_\mathrm{M}=Q_{\mathrm{h}}$. 

The nuclear modification of the jet EEC exhibits a rich structure: an enhancement at small angles due to the jet selection bias, a suppression at intermediate angles due to parton energy loss, and an enhancement at large angles due to both medium response and medium-induced parton splitting. Our results are in quantitative agreement with the CMS and ALICE data on the nuclear modification of the light-flavor jet EEC across different EEC definitions, jet cone sizes, and jet transverse momentum ranges. We have also predicted a flavor hierarchy in the nuclear modification of the jet EEC. Due to the mass effect on parton energy loss, medium response, and medium-induced parton splitting, the nuclear modification of the heavy-flavor jet EEC is predicted to show less suppression at intermediate angles and less enhancement at large angles compared to that of the light-flavor jet EEC, which can be tested by future heavy-ion experiments. Our study suggests that the jet EEC can serve as an ideal probe of the vacuum-to-medium transition and parton mass scales in jet quenching.

The numerical code developed for this work and the data for generating figures of this paper are publicly available in Ref.~\cite{LBTeecGithub}.

\section*{Acknowledgments}

We are grateful to Zhong Yang, Wenbin Zhao, Lin Li, and Yichao Dang for helpful discussions. This work is supported in part by the Hunan Provincial Natural Science Foundation under Grant No. 2026JJ60320, and in part by the National Natural Science Foundation of China (NSFC) under Grant Nos.~12505154, 12575146, 12225503, 12321005 and~12175122.  Some of the calculations were performed at the Nuclear Science Computing Center at Central China Normal University (NSC$^3$), Wuhan, Hubei, China.

\bibliographystyle{h-physrev5}
\bibliography{SCrefs}

\end{document}